# How old is my art? A first-day ranking task introduction

David Marasco (Foothill College)

While many physics instructors utilize ranking task exercises[1] and group work in their teaching, the process is novel enough that many students benefit from an introduction. A ranking task exercise that asks students to evaluate the relative ages of art has been used as a first-day activity. The students are given a selection of images and are told that they are from their instructor’s art collection, and that the students should examine and then arrange them from newest to oldest. Students are given whiteboards and told to record their evidence and reasoning. This activity has multiple positives. It gives students practice with ranking tasks and whiteboards. It demonstrates the utility of small groups, both in terms of a broader collection of knowledge and the power of conversation. Finally, the exploration of something as personal as an art collection humanizes the physics teacher on the first day of class.

The students are given the art in handouts, with no other information. After groups have reached consensus internally, there is a class discussion. During the discussion I clarify information (“My son drew the cat”) as needed, although some instructors may follow a teaching style that more firmly centers student-discovered knowledge. During this debrief I highlight how groups developed deeper insights due to the wide range of backgrounds of their members, and their willingness to explore together.

For those concerned about issues of copyright, arguments could be made that the doctrines surrounding fair use for educational purposes apply. Another approach would be to use works published more than 95 years prior, as in the United States that is the time it takes for works to enter the public domain.

The images I use are presented below, along with common reasoning from student groups. Physics teachers are strongly encouraged to share what is on their own walls at home instead, so that students get a better picture of the human in the front of the classroom.

**Simba, Paolo Marasco, 2015 (fig. 1)**
This art depicting my family’s one-eyed cat was drawn by my son when he was in the fourth grade. If students recognize that it is child-created art, they should be able to quickly sort this into the most newly produced position, as students assume that it was made by one of the instructor’s children. There are interesting conversations on whether or not this is actually child-created art. This piece reinforces the narrative of the humanity of physics teachers.

**Nelly Newton, Paul Hewitt, Prior to 2014 edition of Conceptual Physics, (fig. 2)**
The snowboard in these diagrams suggests that this work is modern. Those who have been exposed to Hewitt’s work in earlier classes can inform their fellow students that it was from one of their previous textbooks, which narrows the date to several decades. Additionally, some of those students also report that the use of Hewitt’s work makes them feel comforted by the familiar, which is a good outcome on the first day of class.

**Untitled, Helen Levitt, ca. 1942, (fig. 3)**
Helen Levitt was widely known for her street photography. Students observe that the photo is in black and white, and also features a vintage automobile. There is no crosswalk, and the men are wearing hats. These details are enough for students to place the time of the art to the first half of the 20th century. Some students also make claims about the elevated tracks on the far left of the frame.

**Michael Faraday, Polyblanck and Maull, 1857, (fig. 4)**
From the tones in this black-and-white photograph most students conclude that it is from the early days of photography. The style of the clothes also argue for the 19th century. The ambiguous objects on the table and what the figure is holding in his hand (a magnet, this is Faraday) end up being less useful clues. Most of the students at this point in their career do not know who Faraday is, so the fact that his name is on the art does not help them. That said, students should be able to place the two black-and-white photos as a pairing in the middle of the age range. I share with them that it is one of my favorite works of art.

**South Wind, Clear Sky, Hokusai, ca. 1830-2, (fig. 5)**
Students recognize this as Asian art, and students from Asia can use language cues to determine that this is a Japanese woodblock print. Those with a facility in art history might know that this is from the “Thirty-Six View of Mt. Fuji” series of prints by Hokusai, the most famous of which is The Great Wave Off Kanagawa. Individuals more immersed in art history can date the work not only due to the fame of its creator, but also the use of the Prussian Blue pigment which was introduced into Japanese prints in the early 19th century. This is the only selection in the author’s collection that is a reproduction rather than an original.

**Excerpt from The Nuremberg Chronicle, Hartmann Schedel, 1493, (fig. 6)**
This is a single page from The Nuremberg Chronicle. It falls under the category of an incunable, a printed book from prior to the year 1500. Students very quickly conclude that this is a very old work, based upon two observations. The first is that the language used is Latin, hence this is from an era before regional languages became dominant in publishing (to be fair, a German-language version was produced almost in parallel). The second important fact is that the people depicted wear crowns and hold scepters and orbs in their hands, representing royalty. This is from when kings ruled Europe, so at least prior to 1800. Some students discuss whether this was hand-copied by a scribe, or was the result of a printing press. Those correctly leaning towards the printing press may know that Guttenberg printed his Bibles in the mid-1450s.

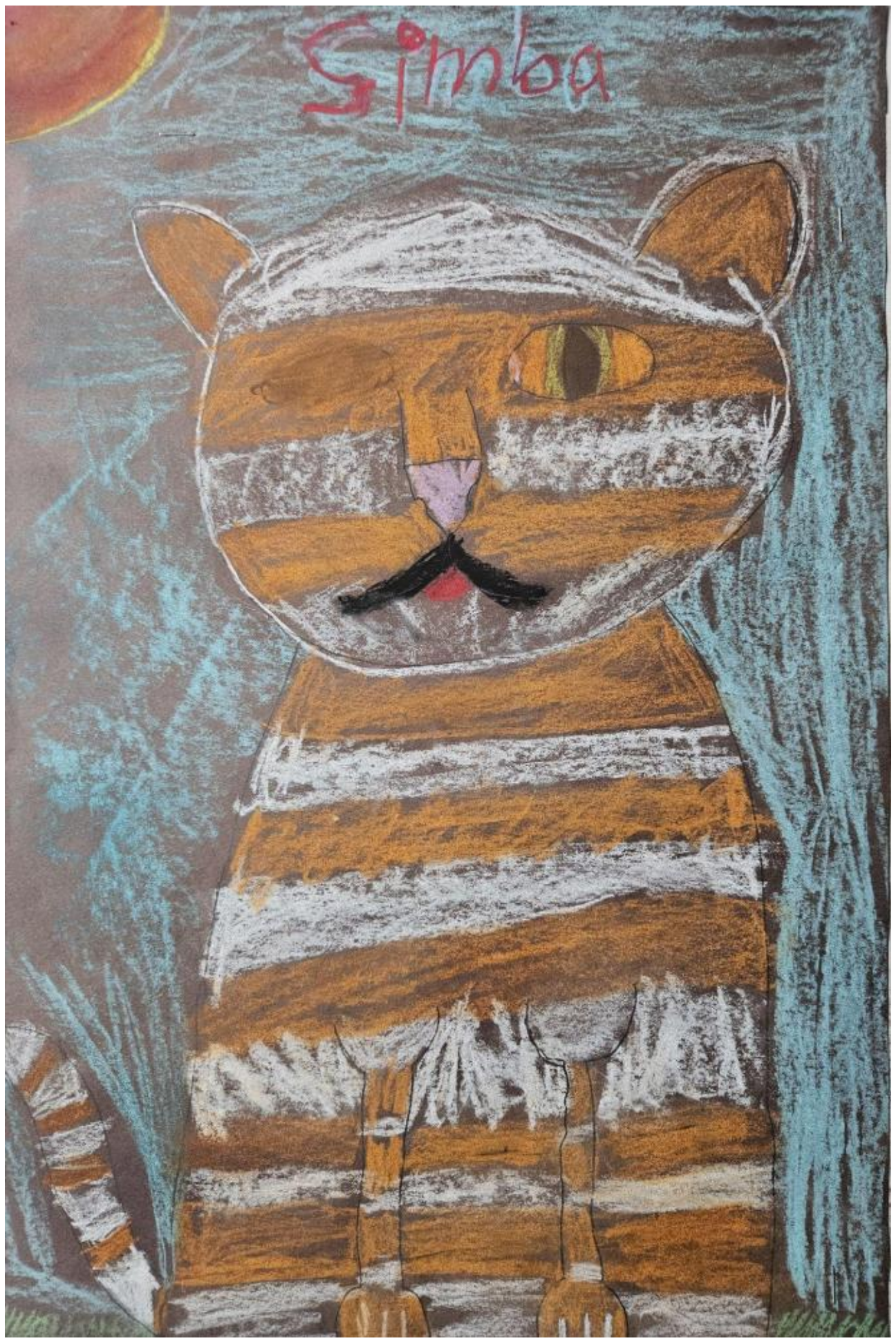

*Figure 1 - Simba by Paolo Marasco*

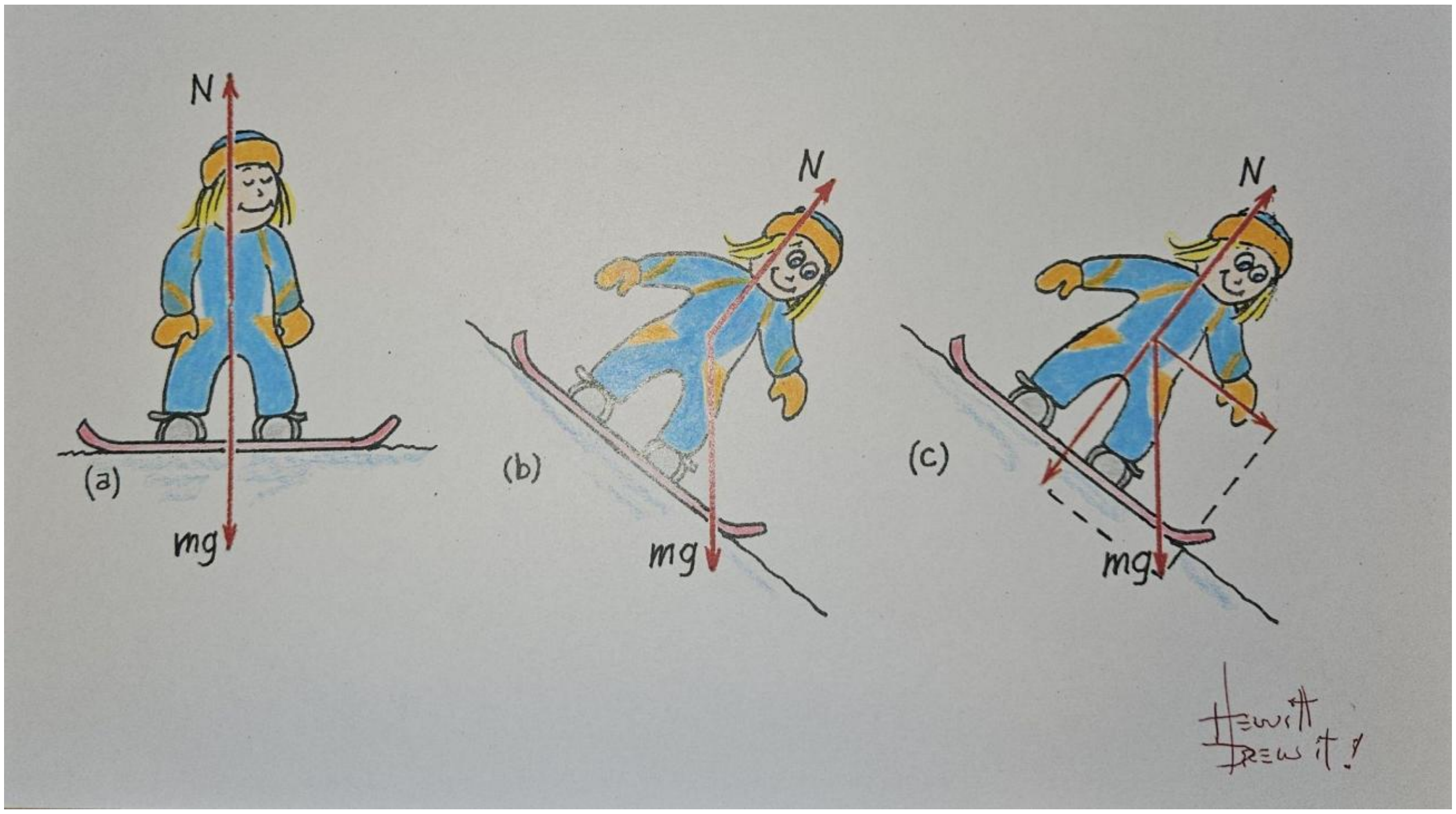

*Figure 2 - Nelly Newton by Paul Hewitt*

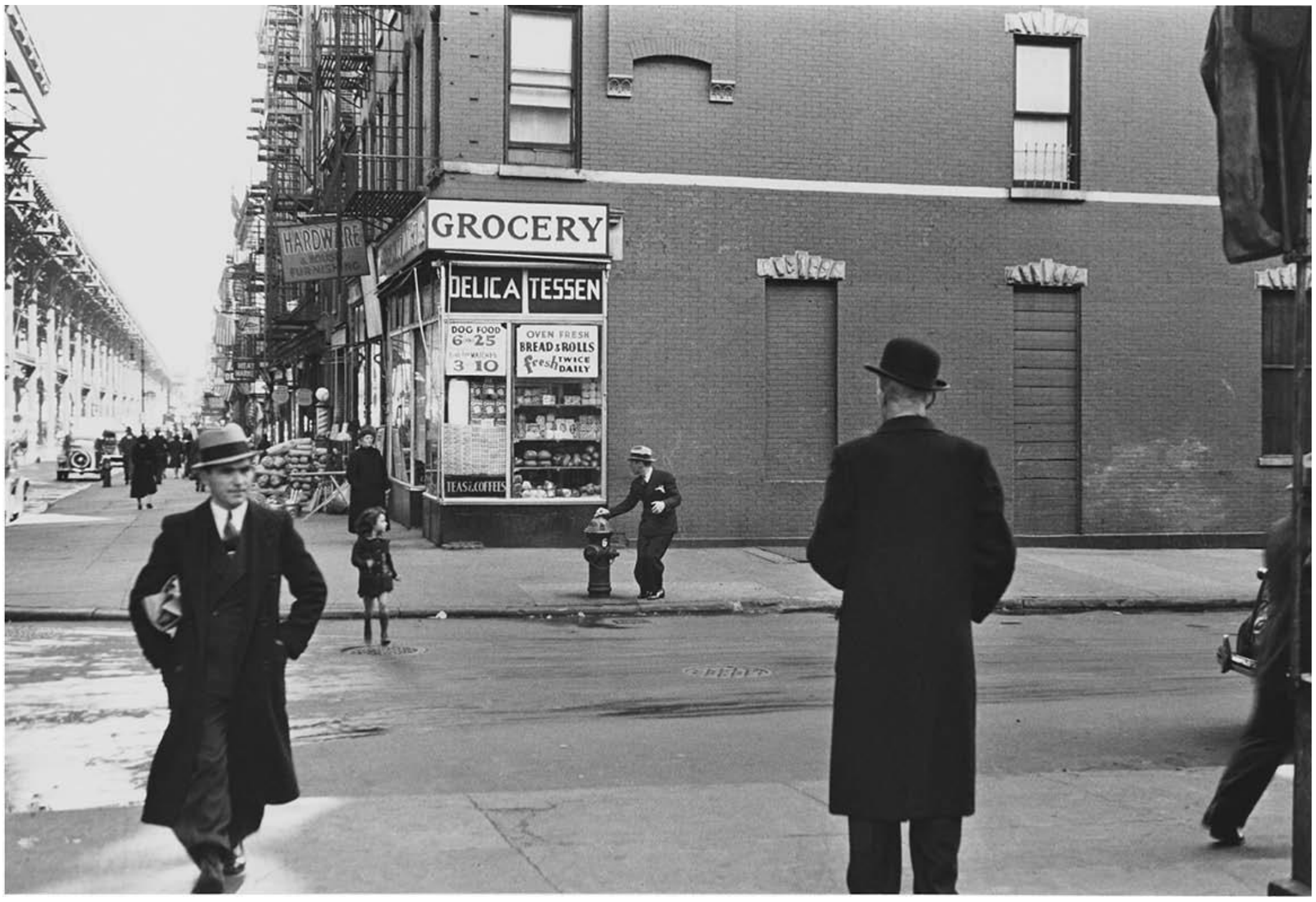

*Figure 3 - Untitled by Helen Levitt*

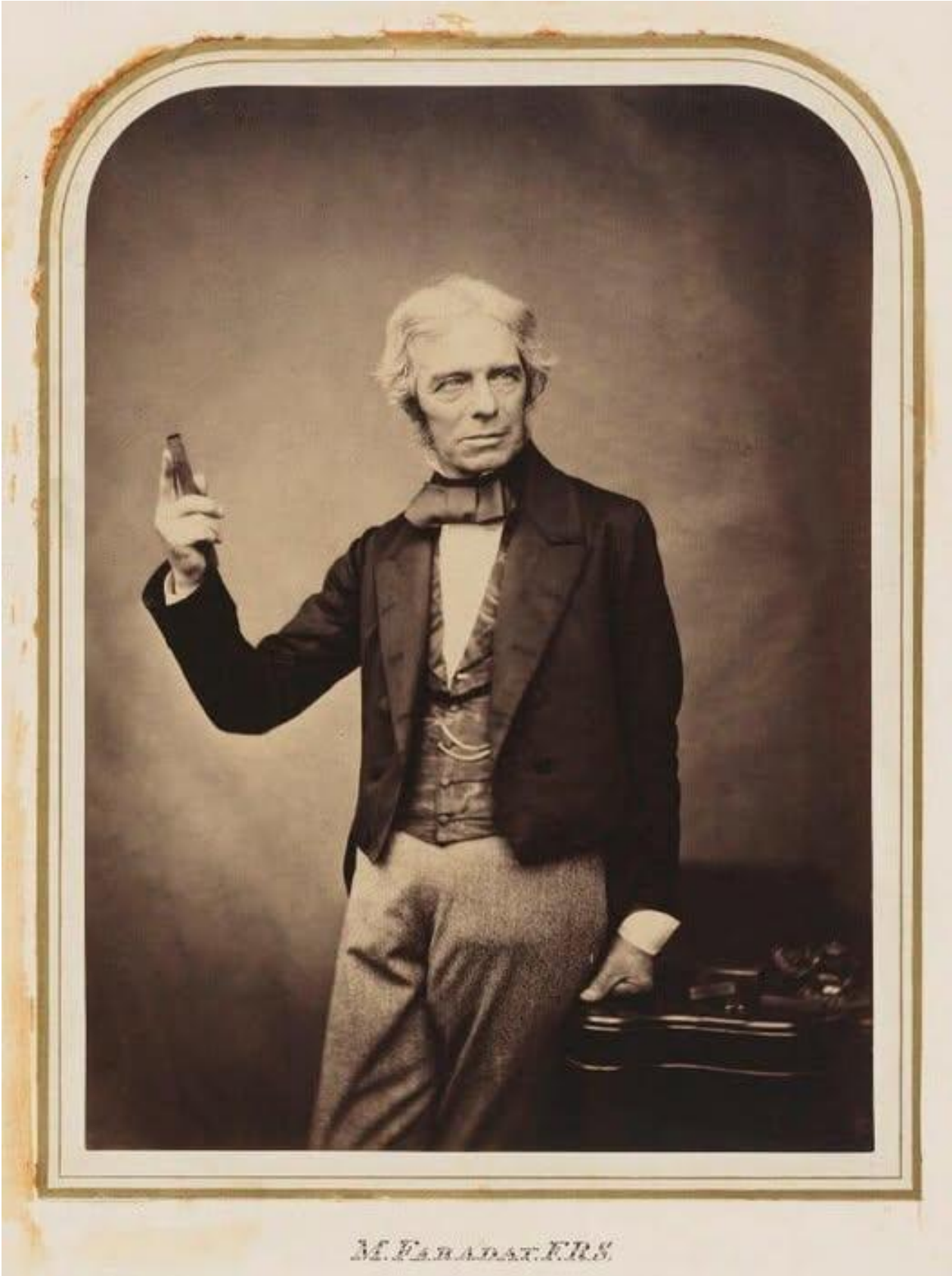

*Figure 4 - Michael Faraday by Polyblanck and Maull*

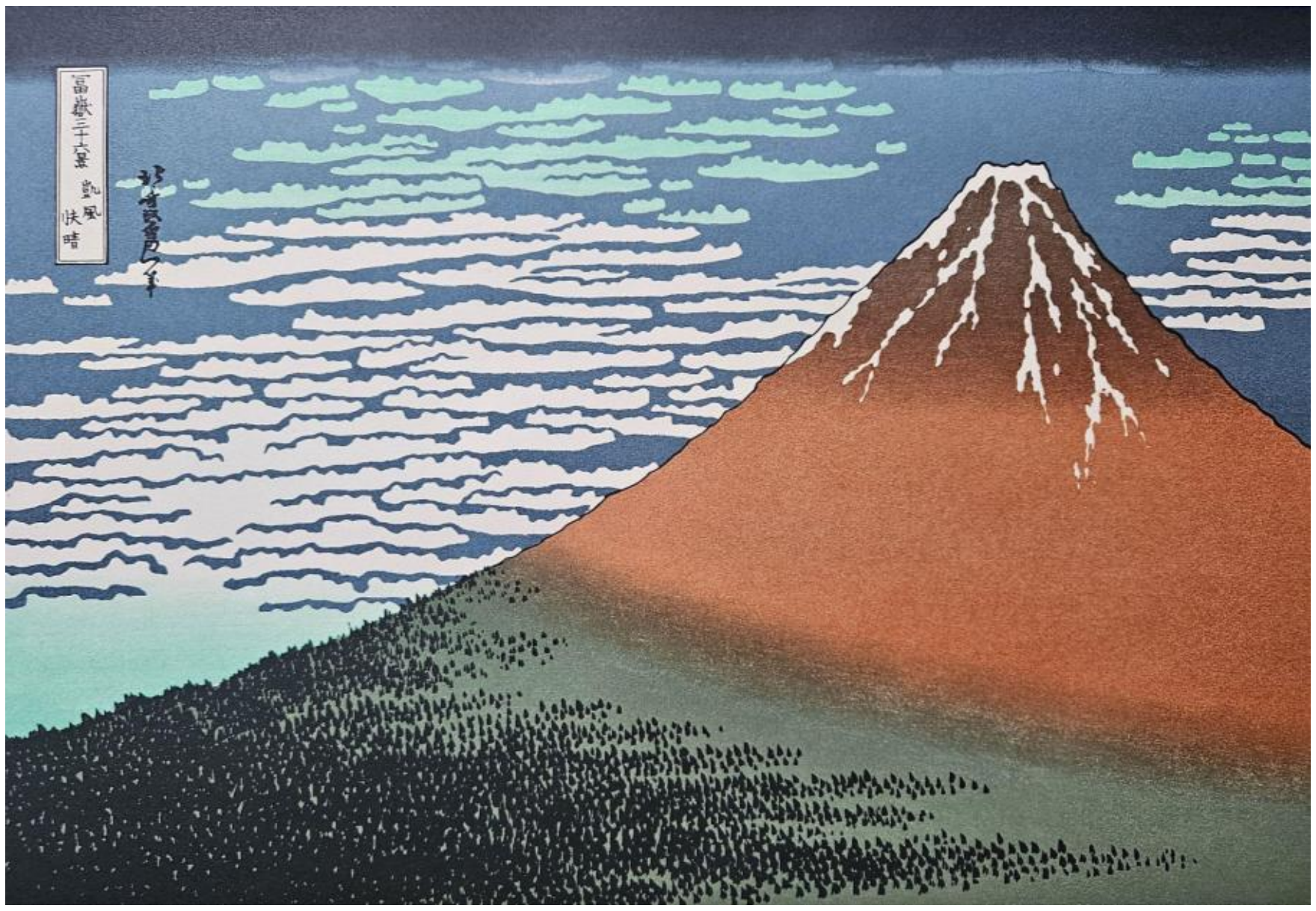

*Figure 5 - South Wind, Clear Sky by Hokusai*

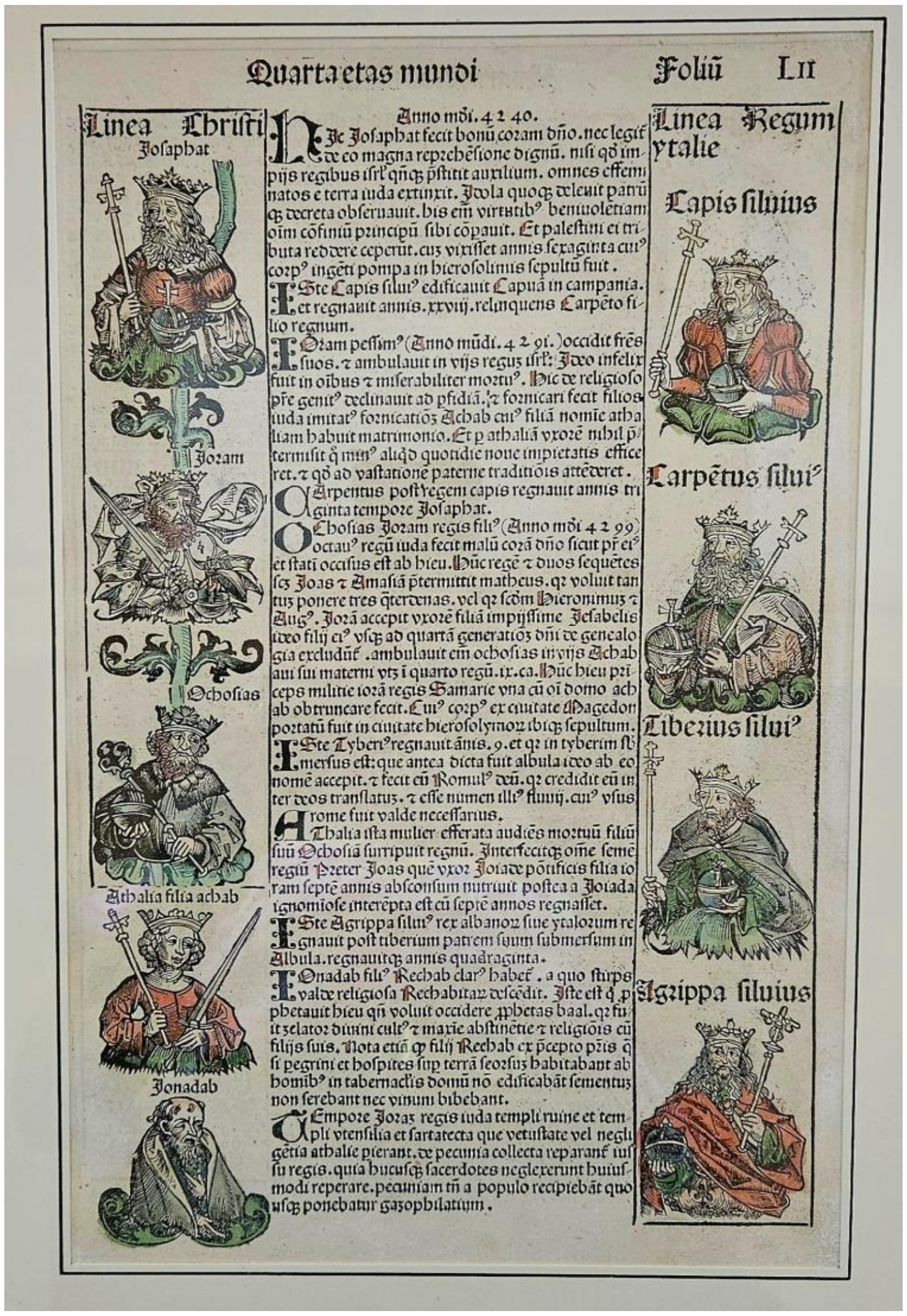

Quarta etas mundi

Foliū LII

Linea Christi

Josaphat

Joram

Ochosias

Athalia filia achab

Jonadab

Anno mōi. 4240.

HIc Josaphat fecit bonū coram dño. nec legit̃ de eo magna reprehēsione dignū. nisi qđ impijs regibus isrł qñqꝫ p̄stitit auxilium. omnes effeminatos e terra iuda extinxit. Idola quoqꝫ deleuit patrūqꝫ decreta obseruauit. his em̄ virtutibꝰ beniuolētiam oīm cōfiniū principū sibi cōꝑauit. Et palestini ei tributa reddere ceperūt. cuꝫ vixisset annis sexaginta cuiꝰ corpꝰ ingēti pompa in hierosolimis sepultū fuit.

ISte Capis siluiꝰ edificauit Capuā in campania. et regnauit annis. xxviij. relinquens Carpēto filio regnum.

IOram pessimꝰ (Anno mūdi. 4291.) occidit frēs suos. ⁊ ambulauit in vijs reguꝫ isrł: Ideo infelix fuit in oībus ⁊ miserabiliter mortuꝰ. Hic de religioso pr̄e genitꝰ declinauit ad ꝑfidiā. ⁊ fornicari fecit filios iuda imitatꝰ fornicatiōꝫ Achab cuiꝰ filiā nomīe athaliam habuit matrimonio. Et ꝑ athaliā vxorē nihil p̄termisit q̊ minꝰ aliqđ quotidie noue impietatis efficeret. ⁊ qđ ad vastationē paterne traditiōis attēderet.

CArpentus post regem capis regnauit annis triginta tempore Josaphat.

OChosias Joram regis filiꝰ (Anno mōi 4299) octauꝰ regū iuda fecit malū corā dño sicut pr̄ eiꝰ et statī occisus est ab hieu. Hūc regē ⁊ duos sequētes scꝫ Joas ⁊ Amasiā p̄termittit matheus. qꝛ voluit tantuꝫ ponere tres q̄terdenas. vel qꝛ scđm Hieronimuꝫ ⁊ Augꝰ. Jorā accepit vxorē filiā impijssime Jesabelis ideo filij eiꝰ vsqꝫ ad quartā generatiōꝫ dñi de genealogia excludūt̃. ambulauit em̄ ochosias in vijs Achab aui sui materni vtꝫ ī quarto regū. ix. ca. Hūc hieu prīceps militie iorā regis Samarie vna cū oī domo achab obtruncare fecit. Cuiꝰ corpꝰ ex ciuitate Magedon portatū fuit in ciuitate hierosolymoꝝ ibiqꝫ sepultum.

ISte Tyberiꝰ regnauit ānis. 9. et qꝛ in tyberim sb̕mersus est: que antea dicta fuit albula ideo ab eo nomē accepit. ⁊ fecit eū Romulꝰ deū. qꝛ credidit eū inter deos translatuꝫ. ⁊ esse numen illiꝰ fluuij. cuiꝰ vsus rome fuit valde necessarius.

AThalia ista mulier efferata audiēs mortuū filiū suū Ochosiā surripuit regnū. Interfecitqꝫ om̄e semē regiū Preter Joas quē vxor Joiade pōtificis filia ioram septē annis absconsum nutriuit postea a Joiada ignomīose interēpta est cū septē annos regnasset.

ISte Agrippa siluiꝰ rex albanoꝝ siue ytalorum regnauit post tiberium patrem suum submersum in Albula. regnauitqꝫ annis quadraginta.

IOnadab filiꝰ Rechab clarꝰ habet̃. a quo stirps valde religiosa Rechabitaꝝ descēdit. Iste est q̇ ꝓphetauit hieu qñ voluit occidere ꝓphetas baal. qꝛ fuit zelator diuini cultꝰ ⁊ maxīe abstinētie ⁊ religiōis cū filijs suis. Nota etiā ꝙ filij Rechab ex p̄cepto pr̄is q̄si ꝑegrini et hospites suꝑ terrā seorsuꝫ habitabant ab homībꝰ in tabernacłis domū nō edificabāt sementuꝫ non serebant nec vinum bibebant.

TEmpore Joraꝫ regis iuda templi ruine et templi vtensilia et sartatecta que vetustate vel negligētia athalie ꝑierant. de pecunia collecta reparant̃ iussu regis. quia hucusqꝫ sacerdotes neglexerunt huiusmodi reperare. pecuniam tñ a populo recipiebāt quousqꝫ ponebatur gazophilatium.

Linea Regum ytalie

Capis siluius

Carpētus siluiꝰ

Tiberius siluiꝰ

Agrippa siluius

*Figure 6 - Excerpt from Nuremberg Chronicle by Hartmann Schedel*